\pdfoutput=1
\documentclass[11pt]{article}

\usepackage[T1]{fontenc}
\usepackage[utf8]{inputenc}
\usepackage[margin=1in]{geometry}
\usepackage{amsmath}
\usepackage{booktabs}
\usepackage{tabularx}
\usepackage{xcolor}
\usepackage{listings}
\usepackage{url}
\usepackage[numbers,sort&compress]{natbib}
\usepackage[hidelinks]{hyperref}

\lstdefinelanguage{pipette}{
  morekeywords={let,filter,derive,window,keep,group,join,sort,take,by,ties,expect,distinct,
    values,series,via,on,as,has,lacks,scalar,case,when,then,else,end,and,or,not,in,is,null,
    keep_left,keep_right,keep_both,pair,desc,asc,nulls,where,over,partition,order,count,sum,
    avg,min,max,last,break},
  sensitive=true,
  morecomment=[l]{--},
  morestring=[b]',
}
\newcommand{\pip}{\textsc{Pipette}}
\newcommand{\code}[1]{\texttt{#1}}

\newcommand{\repourl}{\url{https://github.com/genezhang/pipette}}

\title{\pip: A Self-Checking Query Language for LLM Agents\\[2pt]
\large Learned from One Page, Trained into a 4B Model}
\author{Gene Zhang\thanks{Correspondence: \texttt{genegzhang@gmail.com}}\\
System \& code: \repourl{}}
\date{December 2026, v0.1 preview}

\begin{document}
\maketitle

\begin{abstract}
SQL was designed for people. Today much of it is written by language models, whose failures are
different: they rarely make syntax errors, but they write queries that run and return plausible
wrong answers. We ask whether a query language designed for model authors can be more accurate than
SQL. \pip{} is a pipeline language compiled to PostgreSQL SQL. Its relationships come from declared
foreign keys, its silent SQL defaults (ties at a limit, nulls in comparisons and sorts, window
frames) become explicit policies, and the checks that depend on data run against the data, in the same
snapshot as the query, before an answer is returned. We built it
and evaluated it against plain SQL with three Claude models (Fable~5.2, Sonnet~5.5 and Haiku~5.5),
each given only a 750-word reference, on a 122-question suite of our own and on 495 of the 500
questions of BIRD Mini-Dev.

The language was easy to learn in context: every model wrote it about as accurately as SQL. It was
not more accurate. Against BIRD answers corrected by a blind audit, \pip{} and SQL score 97.3\% and
96.9\% with Fable, 92.2\% and 92.0\% with Sonnet, and 83.1\% and 84.0\% with Haiku, and no paired
difference is statistically significant. \pip{} costs about 1.5 times the prompt tokens. The structural errors its
rules target are now rare in these models' SQL: plain SQL answered 95--100\% of our trap questions.
As a by-product, two blind readers agree that 63 of the 495 gold answers we kept are wrong, which
caps a fully correct system at about 87\% against the benchmark's own gold. We report the design,
the iterations that brought \pip{} to parity, and why it stopped at parity.

We then trained a 4B-parameter model (Qwen3.5-4B) on \pip{} and, on the same questions, on SQL,
from a frontier teacher's verified answers. Untrained, the small model used \pip{} poorly from the
reference (38.0\% on BIRD questions held out from training, against 59.0\% in SQL). Trained, it first
trailed SQL by 4.8 points; after compiler fixes and a second round that added repairs of the
model's own refused programs, the two tie (66.3\% and 66.5\%), with no reference in the prompt and
the same output cost. In that round \pip{} gained more from repair turns (+3.7 points against +2.2)
and was silently wrong less often on our suite (12 questions against 18), but no difference between
the second-round models is statistically significant. SQL trained and run with \pip{}'s data checks did not beat
plain SQL at this size.
\end{abstract}

\section{Introduction}

Text-to-SQL has become the common way for language-model agents to read databases. SQL itself was
designed in the 1970s for people at terminals, then became the language of application developers.
Its surface (clause order, keywords, implicit defaults) is tuned for human writers and readers.
A model is a different author: it does not need to type, it has read a great deal of SQL, and it
fails in different ways.

Studies of model-written SQL find that many wrong queries do not fail: they run and return a
plausible answer. In one study, 56.3\% of the detected errors had no easily observable symptom such
as an execution failure \citep{errorstudy}. The pitfalls behind these silent errors are well known to
database practitioners: a sum after a join that repeats rows (fan-out), \code{COUNT(*)} after a
\code{LEFT JOIN} counting the missing match as one, \code{NOT IN} over a null, comparisons with null,
a \code{LIMIT} that cuts through tied rows, and a descending sort that puts nulls first in
PostgreSQL. Each is a default that SQL applies silently.

This suggests a language designed for model authors, in which those defaults are not silent: either
the program states a policy, or the system checks the data and refuses to return an answer that the
default would have changed. Humans need not write or even read it, since it can be translated to SQL
or to prose. We built such a language, \pip{}, and tested whether it is more accurate than SQL.

The contributions of this report are:
\begin{itemize}
  \item A design for a model-facing query language organized around silent failure, with
        relationships derived from keys, required policies for silent defaults, and data checks
        (\emph{probes}) run in the same snapshot as the query (\S\ref{sec:design}, \S\ref{sec:lang}).
  \item An implementation that compiles to PostgreSQL SQL, and an evaluation harness that compares a
        new language with SQL arm by arm on the same questions (\S\ref{sec:impl}, \S\ref{sec:setup}).
  \item A same-question comparison with three current models: parity with SQL in
        accuracy from a one-page reference, at higher prompt cost (\S\ref{sec:results}).
  \item A study of a small model trained on \pip{} and on SQL from the same verified teacher
        answers, with a control arm that applies \pip{}'s checks to SQL: parity on BIRD questions held
        out from training after two rounds, a larger gain from repair turns for \pip{}, and no gain from the checks
        alone (\S\ref{sec:small}).
  \item A blind two-reader audit of the BIRD Mini-Dev gold answers, showing that the benchmark's own
        answers cap measurable accuracy well below 100\%, and that for the strongest model prompt lines
        tuned to its conventions raise the score while lowering correctness (\S\ref{sec:audit}).
\end{itemize}

\section{Background and related work}
\label{sec:related}

\paragraph{Benchmarks.} Spider \citep{spider} and BIRD \citep{bird} are the standard cross-domain
text-to-SQL benchmarks; Spider~2.0 \citep{spider2} moves to enterprise workflows. We use BIRD
Mini-Dev \citep{birdminidev}, a 500-question subset with a PostgreSQL edition. Jin et al.\
\citep{labelaudit} report annotation errors in 52.8\% of BIRD Mini-Dev items and argue that such
errors distort leaderboards. Our audit (\S\ref{sec:audit}) is narrower, covering only questions some
model missed, but it reaches the same kind of conclusion independently.

\paragraph{Silent errors.} Shen et al.\ \citep{errorstudy} find that 56.3\% of the errors they
detect in in-context-learning text-to-SQL have no easily observable symptom such as an execution
failure. Mahran \citep{fanout} isolates fan-out on BIRD and finds that grain-aware guards cut
fan-out errors from 18.4\% to about 13\% of runs. A benchmark of text-to-ES|QL on BIRD Mini-Dev
questions \citep{esql} finds join-key naming to be the largest failure class, about 45\% of Claude
Opus~4.8's misses. The semantics
of SQL with nulls is subtle enough to have needed a formal treatment \citep{nullsemantics}.

\paragraph{Alternatives to SQL.} Pipe syntax for SQL \citep{pipesql} reorders clauses into a
pipeline starting from \code{FROM}. PRQL \citep{prql} and Malloy \citep{malloy} are pipeline and
semantic-model languages compiled to SQL; Kusto's KQL is a pipeline language whose default join
deduplicates the left side \citep{kql}, a familiar name with unfamiliar semantics. NatSQL
\citep{natsql} simplifies SQL as an intermediate representation for trained parsers. The only
controlled test of pipe syntax with language models we found was negative: in a secondary experiment on
BIRD converted to pipe syntax, open-source models lost 5--20 points against SQLite SQL
\citep{pipeeval}. A study of semantic
layers \citep{semlayer} found that a 4\,KB hand-written document of definitions raised accuracy by 17
to 23 points across three frontier models, a larger effect than any syntax change we know of.

We surveyed about fifty query languages, semantic layers and plan formats before designing \pip{}; the survey is in the
repository (\code{docs/design/pipette\_survey.md}). Its most consistent finding was that silent
defaults recur in every family, and that cardinality is declared by hand in business-intelligence
layers, where a wrong declaration gives silent wrong answers.

\section{Design}
\label{sec:design}

\subsection{Failure classes}
We designed against six classes of model failure:
(F1) clause order and scoping rules;
(F2) silent wrong answers;
(F3) grounding: invented names, mistyped literals, unknown business definitions;
(F4) error messages written for people;
(F5) open-ended effects of writes;
(F6) long idioms such as latest-per-group or relational division.
F2 is the class that matters: a hallucinated column fails loudly, a fan-out sum ships. The design
thesis was to make F2 mistakes unrepresentable or loud, make F3 cheap to repair, and give the agent
structured feedback (F4). We did not expect syntax (F1) to matter, and the evidence above does not
suggest it does; we kept a pipeline because every prefix of it is a valid query whose result can be
inspected.

\subsection{Goals and principles}
The goals were ranked: correctness on the first try, then cheap repair, then few tokens, then
expressiveness at least equal to practical SQL. No token saving may cost accuracy. Human
readability is an explicit non-goal. The main principles were:
\begin{itemize}
  \item \textbf{Wrong is unrepresentable or loud.} A known pitfall becomes a type error or a data
        check, not a paragraph of documentation.
  \item \textbf{A silent default that changes the answer becomes a required argument} (ties at a
        limit, a window frame, the order of a limit).
  \item \textbf{Loud when it happened.} A policy the program chose is reported with what it did on
        this data (``37 of 1,204 rows had a null discount and were dropped'').
  \item \textbf{A familiar name keeps its familiar meaning.} Where a stage shares a name with SQL
        (\code{join}, \code{filter}, \code{group}), it means what SQL means. This was added after the
        survey: frontier models now fail less on unfamiliar syntax than on familiar-looking
        constructs with different semantics \citep{esql,kql}; smaller models still fail on syntax.
\end{itemize}

\subsection{What a linter on SQL cannot do}
Most of the checks below could be run as a linter over SQL. We expected the language itself to
add three things: a per-row aggregate over a relationship (\code{count(orders)} means this
customer's orders, 0 if none, with no join to get wrong), one-word forms for semi- and anti-joins
(\code{has}, \code{lacks}), and a place for definitions and effect previews. The design planned to
separate the two with an arm that runs SQL under the same checks and diagnostics: if \pip{} did not
beat that arm, the value would lie in the checks, not the language. For the frontier models that
arm was not built; it ran only in the small-model study (\S\ref{sec:small}). The frontier
evaluation compares \pip{}, with its checks, against plain SQL without them.

\section{The language}
\label{sec:lang}

\subsection{Overview}
A program is an optional list of \code{let} bindings followed by a pipeline: a source and stages
separated by \code{|}. Figure~\ref{fig:example} shows a program and the SQL the compiler emits for
it.

\begin{figure}[t]
\begin{lstlisting}[language=pipette]
orders
| filter placed_at in last(90d) and status = 'shipped'
| join customer
| group customer.region : revenue = sum(total), n = count()
| take 5 by revenue desc ties: keep
\end{lstlisting}
\begin{lstlisting}[language=SQL]
SELECT customer.region, SUM(orders.total) AS revenue, COUNT(*) AS n
FROM orders
JOIN customer ON customer.id = orders.customer_id
WHERE orders.placed_at >= now() - interval '90 days'
  AND orders.placed_at <= now() AND orders.status = 'shipped'
GROUP BY customer.region
ORDER BY SUM(orders.total) DESC
FETCH FIRST 5 ROWS WITH TIES
\end{lstlisting}
\caption{A \pip{} program and the SQL it compiles to. The compiler also emits a probe that counts
rows tied at the cut, so the result can report that more than five rows were returned.}
\label{fig:example}
\end{figure}

The stages are \code{filter} (also after a group, where SQL needs \code{HAVING}), \code{derive} and
its alias \code{window}, \code{keep}, \code{group}, \code{join}, \code{sort}, \code{take},
\code{distinct} and \code{expect}. Sources are tables, bindings, parenthesized pipelines, and the
generated sources \code{values} and \code{series}, which give a row for every value even where
nothing matches (``every status, 0 where none''). Expressions include \code{has(...)} and
\code{lacks(...)} (semi- and anti-join), \code{scalar(...)}, \code{x in (pipeline)}, \code{case}, a
null default \code{x ?? d}, durations (\code{90d}), date literals, and window functions with an
\code{over (partition ... order ...)} clause. Strings are single-quoted as in SQL; structural words
are recognized by position, and any identifier can be written double-quoted.

\subsection{Relationships}
Relationships are derived from the catalog's foreign keys and never guessed from column names:
\code{orders.customer\_id} referencing \code{customer} gives \code{orders.customer} (to-one) and
\code{customer.orders} (to-many). Whether a relationship is to-one is derived from keys. A to-one
relationship is followed by name inside an expression (\code{customer.referrer.name}); a to-many path
must be aggregated or tested. Outside a group, an aggregate ranges over a relationship per row:

\begin{lstlisting}[language=pipette]
customer | derive n_orders = count(orders) | keep id, name, n_orders
\end{lstlisting}
compiles to a correlated \code{SELECT COUNT(*)}, so a customer with no orders gets 0, not 1.
A join by any other condition must say its cardinality (\code{expect many\_to\_one}); if no key proves
it, the cardinality is checked on the data.

\subsection{Rules checked before running}
Table~\ref{tab:rules} lists the rules the compiler enforces statically. Every diagnostic is JSON with
a kind, a source span and a message, plus candidates and suggested fixes where they apply, so an
agent can repair without parsing prose.

\begin{table}[t]
\small
\begin{tabularx}{\linewidth}{@{}lX@{}}
\toprule
Rule & Rejected example and the fix offered \\
\midrule
Fan-out & \code{customer | join orders | join items | group customer.id : s = sum(orders.total)}:
``a join repeated the rows of `orders' that this aggregates''; aggregate before the join, or per row
of \code{orders}. \code{min}, \code{max} and \code{distinct} aggregates pass. \\
Ties & \code{orders | take 3 by total desc}: rows can tie on the sort keys; choose \code{ties: keep},
\code{ties: break(<columns>)} or \code{ties: error}. Not required when the keys identify a row. \\
Order & a \code{sort} that nothing later preserves. \\
Values & \code{filter status = 'Shipped'} when the catalog lists the column's values; the candidates
\code{shipped}, \code{shipped\_partial} are returned. \\
Names & unknown table, column, relationship or function; the nearest names are returned. \\
Scope & inside a sub-pipeline, a bare column is the inner row; the outer row must be qualified, and
comparing a column with itself is an error. \\
\bottomrule
\end{tabularx}
\caption{Static rules.}
\label{tab:rules}
\end{table}

\subsection{Data checks (probes)}
Some rules depend on the data. For those the compiler emits \emph{probes}: small SQL queries that
return a count of affected rows. The runner executes the probes and the program's SQL in one
read-only, repeatable-read transaction, so they see the same snapshot. A probe either \emph{fails}
(the answer is withheld and the agent gets the count and fixes) or is \emph{observed} (the answer is
returned with a note saying what a stated policy did). For example,
\code{orders | filter discount < 15} compiles to the obvious SQL plus

\begin{lstlisting}[language=SQL]
SELECT COUNT(*) - COUNT(p) AS k, COUNT(*) AS n
FROM (SELECT orders.discount AS p FROM orders) q
\end{lstlisting}
and fails with ``$k$ of $n$ rows are null here and no policy is stated'', offering
\code{discount ?? 0}, \code{discount is not null and ...} or \code{discount is null or ...}.
The probe kinds are: null reaching an operand with no policy; rows a stated null policy or an inner
join affected (observed); rows tied at a \code{take} cut; uniqueness and non-emptiness expectations;
join cardinality; ties in a window's order when the result depends on it; a text literal that
matches nothing but matches a stored value in another letter case or with surrounding spaces; and a
sort on a text column that holds numbers or times of different lengths. The last two were added
after the evaluation found silent wrong answers of exactly those kinds.

\subsection{Defaults that differ from SQL}
Where SQL's default is itself the trap, \pip{} changes it and says so: nulls sort last in both
directions unless \code{nulls: first} is written; an ordered window aggregate with no frame is a
running total over rows rather than over peer groups; \code{first\_value} and \code{last\_value}
see the whole partition; \code{x not in (pipeline)} ignores nulls among the pipeline's values, where
SQL's \code{NOT IN} would then match nothing; and a decimal literal compared with a \code{real}
column is read at that column's precision.

\subsection{Decisions changed by evidence}
Several decisions in the design draft were changed by what the evaluation showed
(Table~\ref{tab:decisions}). Most of them relax a rule that cost a repair turn without catching
an error.

\begin{table}[t]
\small
\begin{tabularx}{\linewidth}{@{}lXX@{}}
\toprule
Topic & Draft & As built, and why \\
\midrule
Nulls & An unacknowledged nullable operand is an error. & Checked on the data; an inner join over a
nullable link reports the rows it drops instead of failing. The failing form cost a repair turn on
most such joins and caught nothing. \\
Ties & \code{ties:} always required. & Optional when the keys identify a row; an unproven tie-break
is checked on the data. Removed the most common rejection. \\
Names & Relationship names only. & A table name is accepted in a \code{join} when one relationship
leads to it. Accepting it everywhere produced silent wrong answers. \\
Sub-queries & Unspecified. & \code{scalar(T)} and \code{x in (T)} read the whole table, as SQL does;
a silently correlated form returned one row's answer for all rows. \\
Literals & Value grounding from statistics. & A case-variant check, and a cast of decimal literals
compared with \code{real} columns; both
were silent empty answers on BIRD. \\
\bottomrule
\end{tabularx}
\caption{Design decisions revised during evaluation.}
\label{tab:decisions}
\end{table}

\section{Implementation}
\label{sec:impl}

\pip{} is an open-source Rust crate (\code{pipette-ql}, about 14,700
lines at the time of the small-model study): a lexer, a recursive-descent parser, a checker and SQL emitter, a runner, and catalog
introspection that reads tables, keys and foreign keys from a live PostgreSQL-compatible server. It
emits PostgreSQL-dialect SQL and does not depend on any one engine; all results below were measured
on PostgreSQL~17. A command-line tool compiles, runs, and renders a schema description for a
prompt. It also applies the same checks to PostgreSQL SQL (\code{--lang sql}), for the control arm of
\S\ref{sec:small}, and reads JSON columns. The test suite has 257 tests; each defect found by review or
evaluation has a regression test. The design document, survey and language reference are in the
repository. The figures in \S\ref{sec:results} were measured with the compiler as it stood then
(117 compiler tests). Not built: correlated \code{apply}, set operations, recursion, parameters,
writes with effect previews, and the catalog of named operators the design describes.

\section{Evaluation setup}
\label{sec:setup}

\paragraph{Models and protocol.} We evaluated Claude Fable~5.2, Claude Sonnet~5.5 and Claude
Haiku~5.5 through the Claude Code command-line interface, one fresh context per question. Sonnet
and Haiku answered every question; Fable answered the trap questions and BIRD. Each question got at
most three turns: if a query failed (a database error, a compiler rejection, or a failed data
check), the model saw the error and could reply with a fix. One sample per question; in this evaluation no
model was trained or fine-tuned on \pip{}.

\paragraph{Arms.} An arm is a prompt plus an executor. The SQL arms received the schema, the
question, and five lines of instructions (\code{sql\_raw}); a variant added an 18-item checklist of
SQL pitfalls (\code{sql\_checklist}). The \pip{} arms received the schema rendered by
\code{pipette describe} and a language reference: about 1,450 tokens at first (estimated from its
length), later a compact
version of 755 words built around worked examples. Later runs gave both languages a turn when the
result was empty or all-null (\code{\_fb}), and two prompt variants added to both languages three lines stating BIRD's answer conventions
(\code{\_conv}; the \pip{} version adds a fourth showing how to write the tie convention in \pip{})
or one line on counting entities once (\code{\_ent}). The \pip{} reference contains worked
examples; the SQL prompts contain none.

\paragraph{Question sets.} (1) A suite written for this evaluation by an agent that had not read the
\pip{} design: a generated B2B sales database (11 tables, 17,945 rows) planted with nulls, ties,
entities with no rows, duplicate names, soft-deleted rows and month-boundary timestamps; 63 trap
questions in 29 categories and 59 ordinary questions, each with a hand-written gold query verified against the data (traps
also have a second formulation and a plausible wrong query). Each question names the columns to
return and states any policy for ties or missing values. (2) BIRD Mini-Dev \citep{birdminidev} in its PostgreSQL edition:
500 questions over 11 databases, each with BIRD's hint. Five were left out because their gold query
returned no rows, more than 20,000 rows, or different rows on re-execution, leaving 495 entries, of
which two are exact repeats (493 distinct questions). Where a figure is a percentage ``of 495'' it
counts entries, as the harness does.

\paragraph{Scoring.} Results are compared as multisets of rows on our suite (as lists when the
question asks for an order) and as sets on BIRD, with column order free and numbers canonicalized;
BIRD uses a relative float tolerance of $10^{-5}$ because its port stores decimals as
single-precision floats. This is more lenient than BIRD's own execution accuracy, so our BIRD
numbers are not comparable with its leaderboard. ``Correct'' counts a question
answered correctly on any of the three turns unless stated as first-try.

\paragraph{Statistics.} Two arms are compared on the same questions. A question both arms got
right, or both got wrong, says nothing about which arm is better, so a comparison uses only the
questions where exactly one arm was right: ``only P'' and ``only S'' in the tables, ``23 questions
against 6'' in the text. If the two arms were equally accurate, each such question would be as
likely to fall on one side as on the other, like the toss of a fair coin. The $p$-value is the
probability, under that assumption, of a split at least as uneven as the one observed, in either
direction (an exact two-sided sign test, the exact form of McNemar's test). For 23 against 6,
$p=0.002$: a split that uneven would arise by chance about once in 400 comparisons of equally
accurate arms. For 17 against 11, $p=0.34$, a split chance alone often produces. We call a
difference significant when $p<0.05$. A difference that is not significant has not been shown to be
zero: it may be too small for the number of questions to reveal, which is why the counts are given
too. Silent errors are compared the same way, on the questions where exactly one arm was silently
wrong. We report many comparisons, so an isolated $p$ just below 0.05 should be read with caution.

\paragraph{Client.} The command-line client was run without its \code{--bare} option, so each
request also carried about 1,200 tokens the client adds on its own, the same for every arm; it
may also have added user-level instructions and memory.

\paragraph{Iteration.} The compiler and the \pip{} prompt were revised about twenty times over two
days, each time from reading the misses of the previous run, much of it on BIRD itself. The SQL
prompts were not tuned. This favors \pip{}, which makes its failure to pull ahead more telling.

\section{Results}
\label{sec:results}

\subsection{The language is learnable in context}
Table~\ref{tab:clean} shows the suite written for this evaluation. On the first run, \pip{} needed a
repair turn on one question in five (Sonnet) to one in three (Fable), and Haiku's \pip{} answers were
silently wrong on 12.7\% of the trap questions. Reading those answers, at least three were defects in
our compiler, not errors by the model. \pip{}'s checks changed the outcome on one question, where the
null check fired on Haiku's program and Haiku's plain SQL was silently wrong (its SQL with the
checklist was right). After revision, both models
answered all 122 questions correctly in \pip{}, as they do in SQL. Learning the language from a page
of reference was not the obstacle the design had feared.

\begin{table}[t]
\centering
\small
\begin{tabular}{@{}llcccc@{}}
\toprule
& & \multicolumn{2}{c}{Traps (63)} & \multicolumn{2}{c}{Ordinary (59)} \\
\cmidrule(lr){3-4}\cmidrule(lr){5-6}
Model & Arm & 1st try & total & 1st try & total \\
\midrule
Fable 5.2  & SQL                      & 100.0 & 100.0 & -- & -- \\
           & \pip{}, first build      & 63.5 & 95.2 & -- & -- \\
           & \pip{}, second build     & 90.5 & 100.0 & -- & -- \\
\midrule
Sonnet 5.5 & SQL                      & 100.0 & 100.0 & 100.0 & 100.0 \\
           & SQL + checklist          & 100.0 & 100.0 & 100.0 & 100.0 \\
           & \pip{}, first build      & 77.8 & 98.4 & 79.7 & 100.0 \\
           & \pip{}, final build      & 98.4 & 100.0 & 94.9 & 100.0 \\
\midrule
Haiku 5.5  & SQL                      & 95.2 & 95.2 & 98.3 & 98.3 \\
           & SQL + checklist          & 96.8 & 96.8 & 100.0 & 100.0 \\
           & \pip{}, first build      & 68.3 & 84.1 & 74.6 & 96.6 \\
           & \pip{}, final build      & 90.5 & 100.0 & 100.0 & 100.0 \\
\bottomrule
\end{tabular}
\caption{Suite written for this evaluation: percent correct on the first try and in total (at most
three turns). The final build is the last one run on this suite (build r); the BIRD runs in
Table~\ref{tab:paired} used builds p, s and t, so the two are close but not identical. A later SQL run of
Haiku scored 100\% on both sets, a measure of run-to-run variation.}
\label{tab:clean}
\end{table}

\subsection{The traps barely trap}
Plain SQL answered 95--100\% of the trap questions, and adding a checklist of pitfalls changed one
or two answers. The structural errors \pip{} was designed to prevent (fan-out, ties, nulls,
outer-join counts) are rare in these models' SQL when the question is clear. Either current models
have learned these pitfalls, or the questions give them away: every question in this suite states
its policy for ties and missing values, which removes much of what a trap could test. Either way, a
language that prevents these errors has little to prevent on such a suite.

\subsection{BIRD against its own gold}
Table~\ref{tab:bird} shows \pip{} on BIRD across builds. It started 0.4 points below SQL with Sonnet,
fell further when the reference was compacted, and then rose with fixes to the compiler (accepting
what models wrote by habit, such as a redundant sort before \code{take} or navigation inside an
aggregate), the \code{window} stage and the literal checks. At its best build it is 2.4 points above plain SQL with Sonnet, and 1.2 points above SQL given
the same empty-result turn; with Haiku the two stay within about a point of each other. For scale: two
samples of the same Fable configuration scored 86.1\% and 86.9\%, and the questions they disagreed
on amount to 2.4 points.

\begin{table}[t]
\centering
\small
\begin{tabular}{@{}lcc@{}}
\toprule
Arm and build & Sonnet 5.5 & Haiku 5.5 \\
\midrule
SQL & 75.6 & 66.3 \\
\pip{}, long reference & 75.2 & -- \\
\pip{}, compact reference & 74.7 & 65.1 \\
\pip{}, fixes from reading misses & 76.8 & 67.3 \\
\pip{}, with \code{window} & 78.0 & 67.5 \\
\pip{}, with \code{values} and literal checks & 76.4 & 66.1 \\
\midrule
SQL, empty-result turn & 76.8 & 67.7 \\
\pip{}, empty-result turn & 78.0 & 66.9 \\
\bottomrule
\end{tabular}
\caption{BIRD Mini-Dev, percent of 495 entries correct against the benchmark's gold, at most three
turns. Each row is one run with one sample per question.}
\label{tab:bird}
\end{table}

\subsection{Auditing the gold answers}
\label{sec:audit}
Reading misses showed that many were not the models' errors. We therefore audited the gold answers
blind. Agents judged 161 questions (every question Fable or Sonnet missed in any arm) from the
question, the gold query and the database only, without seeing any model's answer, and checked each
verdict with queries: 68 gold answers were judged wrong, 65 underdetermined (defensible, but the
question does not fix the answer), and 28 correct. For the 133 flagged questions, an agent that saw
no model output wrote accepted answers: the corrected answer for a wrong gold, and every defensible
reading for an underdetermined one (298 queries). Seven entries with no stable answer (date-dependent, or unanswerable from the data) were left out,
leaving 488 entries, which are 486 distinct questions.

A second reader, blind to the first verdicts and to the mix, read 116 shuffled questions (the 68
judged wrong and 48 controls) under a stricter rule: gold that follows an explicit hint is not
wrong, and ``wrong'' requires a correct query that returns something else. It agreed on 66 of the 68
wrong verdicts (the other two it called underdetermined) and flagged none of the 48 controls as wrong.

Sixty-three entries are wrong by both readers and have a corrected answer whose result differs from
gold's. If both readers are right about them, a system that answers them correctly matches at most
432 of 495 entries (87.3\%) of the benchmark's gold, or 91.3\% counting only the 43 the second
reader rated high confidence. The defects include several that \pip{} was designed to refuse:
counting joined rows where the question asks how many entities, a join that multiplies rows, a
descending sort that picks a null, and sorting numbers stored as text. Others, such as
\code{AND}/\code{OR} precedence, wrong literals and wrong columns, are outside what \pip{} checks. This is an estimate resting on two agent readers from the same model family as the
evaluated models, not a proof, and it ignores defects among questions no arm missed.

\subsection{Scored against audited answers}
Table~\ref{tab:paired} scores each run on the audited answers and compares \pip{} with SQL question
by question. Against audited answers the two languages are level on every model. The largest
difference against gold, Sonnet with the convention lines (23 questions only \pip{} got right, 6
only SQL; $p=0.002$), shrinks to 17 against 11 ($p=0.34$) against audited answers: most of what
\pip{} gained there was matching the benchmark's conventions, not answering more questions
correctly. No difference against audited answers is significant.

\begin{table}[t]
\centering
\small
\setlength{\tabcolsep}{4pt}
\begin{tabular}{@{}llcccccc@{}}
\toprule
& & \multicolumn{3}{c}{Benchmark gold} & \multicolumn{3}{c}{Audited answers} \\
\cmidrule(lr){3-5}\cmidrule(lr){6-8}
Model & Prompt & \pip{} / SQL & only P / only S & $p$ & \pip{} / SQL & only P / only S & $p$ \\
\midrule
Fable 5.2  & base        & 80.7 / 78.8 & 19 / 10 & 0.14 & 97.3 / 96.9 & 10 / 8  & 0.81 \\
           & conventions & 86.4 / 84.4 & 16 / 6  & 0.05 & 94.4 / 94.2 & 8 / 7   & 1.00 \\
Sonnet 5.5 & base        & 78.6 / 77.4 & 15 / 9  & 0.31 & 92.2 / 92.0 & 12 / 11 & 1.00 \\
           & conventions & 79.2 / 75.7 & 23 / 6  & 0.002 & 90.7 / 89.5 & 17 / 11 & 0.34 \\
           & entity line & 76.5 / 75.3 & 19 / 13 & 0.38 & 92.0 / 93.4 & 12 / 19 & 0.28 \\
Haiku 5.5  & base        & 67.3 / 68.3 & 19 / 24 & 0.54 & 83.1 / 84.0 & 24 / 28 & 0.68 \\
           & conventions & 69.1 / 68.5 & 20 / 17 & 0.74 & 83.5 / 83.5 & 22 / 22 & 1.00 \\
           & entity line & 65.2 / 65.6 & 23 / 25 & 0.89 & 82.7 / 82.7 & 27 / 27 & 1.00 \\
\bottomrule
\end{tabular}
\caption{BIRD Mini-Dev, the 486 distinct questions of the 488 audited entries. ``Audited
answers'' uses the accepted answers for the 133 questions the audit flagged and the benchmark's gold
for the rest. Columns: percent correct for \pip{} and SQL, questions only one of them got right, and
an exact two-sided sign test on those counts. ``Base'' runs include the empty-result turn. One sample
per question. The audit covered the misses of the base and convention runs of Fable and Sonnet;
Haiku's misses were audited only where a stronger model also missed (about 40 per arm were not), and
the entity-line runs came later (3 and 7 of Sonnet's misses were not audited), so those audited
scores are understated.}
\label{tab:paired}
\end{table}

\subsection{Prompting to a benchmark's conventions}
The convention lines told both arms to return only the columns asked for, in the order named; to
use the hint's formula or literal exactly even where the question's wording differs; and to return
exactly one row for ``the highest'' even when several tie. With Fable they raised the score against
gold by about six points and lowered it against audited answers by about three
(Table~\ref{tab:paired}). With Sonnet and Haiku they changed little either way. The third line asks the model to break ties arbitrarily, which is the
behavior \pip{}'s tie rule exists to prevent. For the strongest model, then, a benchmark whose gold
encodes such conventions rewards answers that are less correct.

\subsection{Cost}
\pip{} programs are shorter than the equivalent SQL, but every \pip{} prompt carries the reference.
On BIRD's final runs, mean prompt tokens per question were 6,092 against 4,174 for Fable, 6,182
against 4,211 for Sonnet, and 6,537 against 4,294 for Haiku, about 1.5 times as many; most of the
difference is fixed text that prompt caching would discount. These counts include the client's
roughly 1,200 tokens (\S\ref{sec:setup}); without them the ratio for Fable is about 1.6. Mean completion tokens were also higher
(200 against 153, 482 against 403, 701 against 445), which we attribute to the models reasoning about
an unfamiliar language. On the first build, the gap was larger: Sonnet used 7,736 prompt and 875
completion tokens per trap question in \pip{}, against about 3,900 and 238 in SQL. Repair turns add
to both: on the final BIRD runs \pip{} averaged 1.02--1.08 turns per question against 1.01--1.03 for
SQL.

\subsection{What the checks did}
In the final BIRD runs, a compiler rejection or a failed data check occurred on 7 of 495 questions
for Fable, 11 for Sonnet and 26 for Haiku, counted from the per-turn diagnostics in the run records.
When one fired, the next turn usually fixed it: the case-variant literal check fired on 1, 1 and 5
questions, and each of those ended correct; the fan-out rule fired on 1, 3 and 3, and the Fable and
Sonnet cases ended correct while Haiku's three did not. Checks that fire on 1--5\% of questions can
move the headline only by that much.

\section{Small models trained on \pip{}}
\label{sec:small}

The frontier models above know SQL well and learned \pip{} from a page. A small model knows less
SQL, and a page of reference costs it relatively more, so we asked whether a small model trained on
\pip{} does better than the same model trained on SQL. The plan and every arm are in the
repository, in \code{docs/design/}\allowbreak\code{pipette\_small\_model.md}; the results are in
\code{eval/results/}\allowbreak\code{2026-12-16-small-model/}.

\paragraph{Model and training.} The base model is Qwen3.5-4B \citep{qwen35}, fine-tuned with LoRA
\citep{lora} for one epoch on a single machine with 128~GB of unified memory (AMD Ryzen AI Max+
395), at a median of 535 tokens per second; an epoch took 5.1 to 7.5 hours. Training and evaluation use the
model with its thinking mode off. A trained model is served with llama.cpp \citep{llamacpp} at
bf16 and sees only the schema and the question: no language reference. Decoding is greedy, with at
most three turns as before.

\paragraph{Training data.} Sonnet~5.5 was the teacher. It answered BIRD's training questions (8,631
of 9,428 after the exclusions of \S\ref{sec:setup}) and 1,567 \emph{coverage} questions it had
written itself, each with a reference query, for patterns BIRD's training questions rarely need
(anti-joins, top-$N$ per group with ties, groups that must show zero, running totals, ``all of''
questions). It answered each question twice from scratch, once in SQL under the data checks and
once in \pip{}, and a question entered training only when both answers matched its gold, so the
arms train on the same questions and differ only in language. That left 7,362 questions. Three
models were trained: S1 on SQL (question and final query), S2 on SQL with the checks' repair
conversations, and P1 on \pip{} with its repair conversations; loss is on the final answer of a
repair. S2 is the control the frontier evaluation lacked: SQL with \pip{}'s checks in training
and at inference (\code{pipette run --lang sql} applies them to SQL).

\paragraph{Test sets.} Our suite (122 questions, called the clean suite below); BIRD dev without
Mini-Dev (977 of the 1,039 dev questions not in Mini-Dev; most of the others were excluded because
their gold query timed out or returned no rows or too many), on databases the training never saw;
and LiveSQLBench-Base-Full~v1 \citep{livesqlbench}, its 411 SELECT tasks split by database into
dev (208) and test (203), with the knowledge entries each task uses given as a hint, as BIRD's
evidence is. LiveSQLBench's schemas are larger and its queries use JSON columns and
domain-specific definitions, unlike anything in the training data.

\paragraph{Iteration.} After the first round (v1) we read P1's 107 BIRD dev questions that S1 got
right and P1 did not. By our classification, 62 were the model's own errors, 24 benchmark
artifacts (debatable gold, answer shape), 15 cases where a check or its diagnostic was wrong or
unhelpful, 3 gaps in the language and 3 semantic traps (two of \pip{}'s own, one PostgreSQL's
integer division carried over). We fixed the compiler
(among other things: a group key reached through a missing link now drops those rows, as an SQL
inner join does, with an observation; \code{/} keeps the fraction, with \code{div} for integer
division; a per-row aggregate over a to-many relationship compiles to one grouped pass, which took
one query from 164~s to 1.7~s), checked the fixes by running all 23,906 \pip{} programs the models
had written through both compilers, and re-scored P1 without retraining. For the second round (v2),
the teacher's captured conversations were replayed through the fixed compiler, and each trained
model answered every training question once more at temperature 0.8. A program it wrote that the
executor refused became a repair example: the question, that program, the diagnostic, and the
correct answer (the teacher's where there was one). This gave 890 such examples for P1 and 608 for
S1, and 259 more usable questions (7,621), 240 of them through the model's own correct answer. P1 and S1 were retrained from the base model on the new
sets; S2 was not.

\begin{table}[t]
\centering
\small
\caption{Qwen3.5-4B. Correct on any turn, except the ``wrong, silent'' column; the last column is
mean output tokens per BIRD question. Untrained arms get the reference (\pip{}) or nothing (SQL);
trained arms get neither.}
\label{tab:small}
\begin{tabular}{lrrrrrr}
\toprule
 & \multicolumn{2}{c}{Clean suite} & BIRD dev & \multicolumn{2}{c}{LiveSQLBench} & Out \\
\cmidrule(lr){2-3}\cmidrule(lr){5-6}
Arm & correct & silent & w/o Mini-Dev & dev & test & tok. \\
\midrule
Untrained, SQL & 78.7 & 20.5 & 59.0 & 7.7 & 5.9 & 75 \\
Untrained, \pip{} + reference & -- & -- & 38.0 & 1.4 & 1.0 & 156 \\
\midrule
S1 v1, SQL & 85.2 & 14.8 & \textbf{67.9} & 5.3 & 4.9 & 59 \\
S2 v1, SQL + checks & 82.8 & 13.1 & 66.5 & 5.8 & 3.9 & 60 \\
P1 v1, \pip{} & 82.0 & 12.3 & 63.1 & 9.1 & 4.4 & 61 \\
P1 v1, fixed compiler & 86.9 & \textbf{9.8} & 64.4 & \textbf{10.1} & 4.9 & 60 \\
\midrule
S1 v2, SQL & 83.6 & 14.8 & 66.5 & 6.2 & 3.0 & 60 \\
P1 v2, \pip{} & \textbf{87.7} & \textbf{9.8} & 66.3 & \textbf{10.1} & \textbf{5.4} & 61 \\
\bottomrule
\end{tabular}
\end{table}

\paragraph{Results.} Table~\ref{tab:small} has the numbers; paired tests are on the same questions.
\begin{itemize}
  \item \textbf{Untrained, the 4B model uses \pip{} poorly.} From the reference alone it scored 38.0\%
        on BIRD dev against 59.0\% in SQL, with 36.8\% of questions ending in failure. At this size
        the language has to be trained.
  \item \textbf{Trained once, SQL led.} S1 v1 beat P1 v1 on BIRD dev by 4.8 points (107 questions
        against 60, $p<0.001$). The compiler fixes alone, without retraining, recovered 1.3 points
        (15 questions gained, 2 lost, $p=0.002$), measured on the questions the fixes were found on.
  \item \textbf{After the second round, they tie.} P1 v2 and S1 v2 score 66.3\% and 66.5\% on BIRD
        dev (66 questions against 68, $p=0.93$). Of the 4.8-point gap, P1 closed 3.2 points (1.3 from
        the fixes, 1.9 from its second round: 59 questions against 40, $p=0.07$); the rest is S1
        falling 1.4 points in its second round (35 against 48, $p=0.19$, not significant).
  \item \textbf{In the second round, \pip{} recovered more in repair turns.} P1 v2 went from 62.6\%
        on the first try to 66.3\% on BIRD dev, S1 v2 from 64.3\% to 66.5\%; on the clean suite, from
        82.8\% to 87.7\% against no gain at all for SQL (83.6\%). P1 v2's first turns were also refused
        more often (104 questions against 71); per first-try miss on BIRD dev it recovered 9.9\%
        against 6.3\%.
        In the first round the two recovered equally on BIRD dev (+4.1 and +4.0 points). The model's
        own repairs were in both second-round training sets; \pip{}'s diagnostics name the problem
        and a fix, where a database error mostly does not. We did not test this difference
        statistically.
  \item \textbf{Fewer silent errors on the clean suite, not significant.} P1 v2 was silently wrong
        on 12 questions and S1 v2 on 18 (paired: 8 against 14, $p=0.29$); in total correct, 13
        against 8 ($p=0.38$). On BIRD dev the silent-error counts are nearly equal (286 and 291).
  \item \textbf{LiveSQLBench is at the floor for every arm.} P1 v2 leads on both halves (dev: 11
        questions against 3, $p=0.06$; test: 9 against 4, $p=0.27$), but every arm is below 11\%.
        Most failures are real errors on schemas unlike the training data's (mixed-case names, JSON
        fields, invented columns); the training data, drawn from BIRD, does not cover them.
  \item \textbf{The checks did not help SQL at this size.} S2 v1, trained and run with the data
        checks on SQL, scored below S1 v1 on both sets (BIRD dev: 36 against 49 questions,
        $p=0.19$; clean suite: 4 against 7). This is the control the frontier study lacked, run at 4B
        only.
  \item \textbf{Cost is the same.} Trained models write about 60 output tokens per BIRD question in
        either language. \pip{}'s schema rendering makes its first prompt about 16\% longer (2,249
        tokens against 1,937 on BIRD dev). In training, P1 v2's answers were 397k tokens over
        8,907 examples and S1 v2's 488k over 8,229: \pip{} programs are shorter.
\end{itemize}

An early P1 evaluation ran with the thinking mode on, which the model was not trained for; it
reasoned at length and often ran out of tokens before answering. Those runs are excluded.

\section{Discussion}
\label{sec:discussion}

\paragraph{Why no gain.} We see three reasons. First, the errors \pip{} prevents are now uncommon in
these models' SQL. Second, what decides a BIRD question is mostly the question's meaning and the
gold's correctness: in one earlier analysis of the 111 questions a \pip{} run of Sonnet missed, by one reader, 38 were wrong gold, 33 ambiguous
questions and 25 differences of answer shape (extra or missing columns), against 11 model errors and
4 caused by \pip{} itself. A language cannot resolve an ambiguous question. Third, \pip{} is
deliberately SQL-shaped in its vocabulary. We suspect that models largely transfer their SQL knowledge
to it, which would explain both why it was easy to learn and why it did not change their answers.

\paragraph{What the checks show.} The clearest evidence is the case-variant literal check: it fired
on 7 BIRD questions across the three models, each a comparison that would have matched nothing,
and every one ended correct after a single repair. The fan-out rule was repaired by Fable and Sonnet
but not by Haiku. The \code{text\_order} check never fired on BIRD, and the strict null check on inner joins
cost repair turns without catching an error, which is why it was narrowed (it caught one silent error
elsewhere, on our suite). Several
defects the audit found in BIRD's gold are of the kinds these checks target, but we did not run the
checks on the gold queries. None of these checks needs a new language: each is a property of a
query and a snapshot, and could be computed for SQL. Our results are therefore consistent with the
fallback the design named in advance (ship the catalog, the data checks and the diagnostics for SQL,
and keep the language only where it adds something SQL cannot express, such as effect previews for
writes), but they do not test it at the frontier, because no frontier SQL arm ran with the checks.
At 4B the control did run, and it did not support the fallback: SQL trained and run under the checks
scored slightly, not significantly, below plain SQL (\S\ref{sec:small}).

\paragraph{What training changed.} For the small model the language was not free: untrained, it
used \pip{} poorly from a page, and its first trained version trailed SQL. Two thirds of the gap
closed through the compiler's fit to what the model wrote (fixes found by reading its misses) and
training on repairs of its own refused programs; the remaining third was SQL's own second round
scoring lower, within noise. In the second round, \pip{}'s diagnostics, which name the problem
and propose a fix, turned more first-try failures into correct answers than database errors did,
at the same output cost; in the first round they did not. If the checks are worth something at this size, it is through the diagnostics that come with
the language, not through refusing SQL.

\paragraph{Benchmarks.} Measured accuracy on BIRD Mini-Dev is bounded well below 100\% by its gold
answers, and for the strongest model, prompts that align with its conventions raised the score
while lowering correctness. We
think comparisons between languages, prompts or systems on such a benchmark should report both
scores, or at least a paired comparison, since a shared ceiling compresses real differences.

\section{Limitations}
\label{sec:limits}
\begin{itemize}
  \item \textbf{One model family.} All evaluated models are Claude models, and the audit readers and
        the author of our suite were Claude agents too. Shared blind spots between author, reader and
        model would bias the audit toward the models' own readings.
  \item \textbf{One sample per question.} Differences of one to two points are within run-to-run
        variation; we report paired tests but did not run repeated samples except for one Fable
        configuration.
  \item \textbf{Tuning on the test set.} The \pip{} compiler and prompt were revised by reading BIRD
        misses. This favors \pip{}; it cannot explain a null result, but it means the numbers are not
        held-out estimates.
  \item \textbf{Partial audit.} Only questions some model missed were audited, and Haiku's misses
        only where a stronger model also missed. One reader wrote each accepted answer, and exact
        value comparison rejects some correct ratio answers.
  \item \textbf{Our suite.} The trap and ordinary questions were written for this evaluation from
        known pitfalls, not from observed failures; they state their tie and null policies, and the
        strongest models saturate them.
  \item \textbf{The checks on SQL, at 4B only.} The design's control arm, SQL run under \pip{}'s
        data checks and structured diagnostics, ran only in the small-model study, and only in its
        first round. For the frontier models we cannot say how much of \pip{}'s behavior comes from
        the checks and how much from the language. Other planned controls were not run: a
        pre-registered margin with a power calculation, grading on several data instances, and SQL
        worked examples matching \pip{}'s.
  \item \textbf{The small-model study.} One base model, one training seed, one epoch, one sample per
        question, and a teacher from the same model family as the auditors. The compiler fixes
        between rounds came from reading P1's misses on BIRD dev and on our suite, so those two sets
        are not held out for the fixes; LiveSQLBench's test half was never read. The training data
        comes from BIRD's databases only, which is likely why every arm is near the floor on
        LiveSQLBench. S2 was not retrained in the second round.
  \item \textbf{Harness details.} The client added about 1,200 tokens and possibly user-level
        context to every request (\S\ref{sec:setup}). Scoring is more lenient than BIRD's
        own. The empty-result turn also fires on a single all-null row, which is the correct answer on
        two BIRD entries. For ties, only gold's row or the full tie set is accepted. Above 20,000 rows
        the \pip{} executor truncates where the SQL executor fails (one BIRD question).
  \item \textbf{Scope.} No writes, no schemas without declared keys, no domain definitions, one
        small model, and no constrained decoding. These are where the design expected the largest
        gains, and apart from the small model they remain untested.
\end{itemize}

\section{Future work}
\label{sec:future}
\paragraph{Ambiguity.} The largest loss no check catches is a question with two readings. We are
adding \code{fork}, which continues one pipeline along several named paths on one snapshot, and
\code{readings}, a fork whose paths are readings of the same question: the runner compares their
answers and reports whether the choice matters on this data, instead of the model guessing. A
question set with deliberate ambiguity, built from training data only, will measure how often a
model flags it and how often it flags a question that has one reading. Saved results that keep their
keys and relationships across an agent's steps are the second addition (design in
\code{docs/design/fork\_and\_save.md}).

\paragraph{Small models.} More and broader training data (schemas like LiveSQLBench's, JSON, domain
definitions), the rest of the planned model sizes (0.8B to 9B), constrained decoding from \pip{}'s
grammar, and reinforcement from execution feedback. Each also needs the SQL-with-checks control
retrained alongside.

\paragraph{Beyond.} Writes with effect previews on a branch, which SQL cannot express; schemas with
no declared foreign keys, where relationships must be proposed and confirmed; and a catalog of named
operators and domain definitions retrieved per question, which the semantic-layer evidence
\citep{semlayer} suggests is worth more than syntax.

\section{Conclusion}
We designed a query language for model authors around the failure that matters most in model-written
SQL, the silent wrong answer, built it, and compared it with SQL on the same questions with three
current models. It was learnable from a page of reference, reaching SQL's accuracy without training.
It was not more accurate, and it cost more tokens. Where its checks fired they mostly led to a
correct answer, but they fired rarely, and they belong to the system rather than to the syntax;
testing them on SQL at the frontier is the obvious next comparison. Trained into a 4B model, the
language reached SQL's accuracy on BIRD questions held out from training, with no reference in the
prompt; in the second round it recovered more often from its own errors and was silently wrong less
often on our suite, though none of these differences is significant; the checks applied to SQL did not help at that size. Along the
way we found that roughly one in eight of the BIRD Mini-Dev gold answers we used is wrong by two
blind readers' judgment, which limits what that benchmark can show.

\section*{Use of AI assistance}
The language design, the survey, the implementation, the evaluation harness, the question suite, the
gold audits and drafts of this report were produced with Claude agents (Anthropic) working under
the author's direction; the author made the design decisions and reviewed the results. Independent
review agents checked the code and the reported figures. The frontier models evaluated, and the
teacher of the small-model study, belong to the same family, which is a threat to validity
discussed in \S\ref{sec:limits}.

\section*{Availability}
The compiler, the language reference, the design document, the survey, the evaluation harness, the
question suite with its fixture, and the per-run summaries are at \repourl{}
(MIT or Apache-2.0): \code{src/}, \code{docs/design/pipette.md},
\code{docs/design/pipette\_survey.md} and \code{eval/}; the small-model plan is
\code{docs/design/pipette\_small\_model.md} and its results are in
\code{eval/results/2026-12-16-small-model/}. BIRD Mini-Dev is licensed
CC~BY-SA~4.0 and is not redistributed; the harness builds it from the public download, and the audit
verdicts are published by question identifier only. LiveSQLBench's ground truth is distributed by its
authors on request; neither it nor anything derived from it is redistributed.

\bibliographystyle{plainnat}
\bibliography{references}

\end{document}